\documentclass[11pt,twoside]{article}

\usepackage{amsmath,amssymb,mathrsfs,graphicx}
\usepackage{lmodern}
\usepackage[small,sc]{caption}
\usepackage{booktabs,array}
\usepackage{url}
\usepackage[hidelinks]{hyperref}
\hypersetup{
  pdftitle={Cross-Measuring the Topics and Characters of Othello via Dynamic Networks},
  pdfauthor={Rocco Coronato, Marco Lenci, Andrea Magnavacchi},
  pdfkeywords={Othello; semantic domains; dynamic networks; centrality measures; null models; computational literary studies}
}

\pdfmapfile{=lm.map}
\pdfmapfile{+cm.map}
\pdfmapfile{+cmextra.map}
\pdfmapfile{+symbols.map}
\pdfmapfile{+rsfs.map}

\graphicspath{{figures/}}

\makeatletter
\@addtoreset{equation}{section}
\makeatother

\begin{document}

\title{\textbf{Cross-Measuring the Topics and Characters of
\emph{Othello} via Dynamic Networks}}

\author{
\scshape
Rocco Coronato\thanks{
Dipartimento di Studi Linguistici e Letterari, University of Padova,
Via Vendramini 13, 35137 Padova, Italy. Email:
\nolinkurl{rocco.coronato@unipd.it}.}
,
Marco Lenci\thanks{
Dipartimento di Fisica e Astronomia, University of Bologna,
Via Irnerio 46, 40126 Bologna, Italy. Email:
\nolinkurl{marco.lenci@unibo.it}.}
\thanks{
INFN, Sezione di Bologna, Viale Berti Pichat 6/2,
40127 Bologna, Italy.}
\\[2pt]
\scshape
Andrea Magnavacchi\thanks{
Istituto di Istruzione Superiore Cattaneo Dall'Aglio,
Via G. Impastato 3, 42035 Castelnovo ne' Monti (RE), Italy. Email:
\nolinkurl{magnavacchi.a@cattaneodallaglio.istruzioneer.it}.}
}

\date{}

\maketitle

\begin{abstract}
Criticism of \emph{Othello} has long been mainly organised around race and gender. A topic model of the descriptors attached to 351 interpretive articles in the MLA International Bibliography (1990--2026) shows that its nine main topics cover only 22\% of those descriptors, and the characters never use most of that vocabulary. This study starts instead from the words the characters speak. Fourteen semantic domains, each defined by a list of early modern keywords, are traced through the Folger text in two kinds of weighted network. In the first, characters are the nodes, linked when they exchange keywords of a domain. In the second, the domains are the nodes, linked when one follows another within a window of text. Centrality rankings are recomputed at the end of each of the fifteen scenes. The tiers of the ranking hold when the window shrinks from 2,000 to 50 characters and when every list is cut to its twenty most frequent keywords (Kendall's $\tau$ between 0.85 and 0.98). Yet the ranking of domains follows keyword frequency almost exactly (Spearman's $\rho = 0.98$). A permutation null model separates the two effects. Once frequency is controlled for, Truth and Virtue cluster with other domains more than chance predicts, and Truth keeps this excess when the labels are permuted only within each scene. Death clusters too, but only because its words gather in the densest scenes of Act 5. The dynamic rankings also show a marked shift at the temptation scene (3.3): Power, first or second until then, declines without interruption, and its words become far less frequent, while Love and Mind move to the top. Network centrality thus measures the frequency of a topic, and only a null model shows which topics organise the play.

\bigskip\noindent
\textbf{Keywords:} \emph{Othello}; semantic domains; dynamic networks; centrality measures; null models; computational literary studies
\end{abstract}

\section{Introduction}

\subsection{Literature and networks}

In Act 2 of \emph{Othello}, the Venetians anxiously await the return of their general from battle at sea with the Turks. Montano, a minor character, scans the horizon in search of both ship and general, ``As well to see the vessel that's come in / As to throw out our eyes for brave Othello'' (2.1.41--42). Neither seems to arrive in this ``indistinct regard'' (2.1.44), which embodies a poetics of indeterminacy often found in Shakespeare's works. This ambiguity makes it hard to pinpoint the central themes of his plays, and it invites an uncanny comparison with his contemporary Caravaggio~\cite{coronato2017}.

Montano's predicament can be extended to a broader inquiry. What is \emph{Othello} about? Or, in more measurable terms, what do its characters talk about? Which themes are emphasised, by whom, and in which parts of the play? Can a complex system capture the interplay between intertwined characters and themes?

One approach is to examine what critics identify as the main themes of the play. \emph{Othello} has received sustained attention in Shakespeare criticism. From 1990 to 2026 alone, the MLA International Bibliography (EBSCO) lists 849 articles with \emph{Othello} as a subject. After excluding articles on performance history, translation and later rewritings, 351 articles remain that are devoted to interpreting the play. We compiled the 1,124 subject descriptors attached to these articles and applied Latent Dirichlet Allocation~\cite{blei2003} to them. The result is a list of nine major topics, with their keywords and frequency (Table 1).

\begin{table*}[htbp]
\centering
\caption{Topic model of the descriptors attached to articles on the interpretation of \emph{Othello} (MLA International Bibliography, 1990--2026).}\label{tab1}
\small
\begin{tabular}{p{0.24\textwidth}p{0.62\textwidth}r}
\toprule
\textbf{Topic} & \textbf{Keywords} & \textbf{Hits} \\
\midrule
Character analysis & Othello, Desdemona, Iago, Emilia (as characters) & 35 \\
Race & racism, racial prejudice, Black identity, ethnic identity, racial stereotypes & 31 \\
Literary techniques & rhetoric, metaphor, symbolism, imagery, narrative technique & 31 \\
Power and manipulation & villain, deception, manipulation, power, evil & 29 \\
Psychological aspects & jealousy, desire, passion, emotions, self-identity & 29 \\
Social themes & social justice, otherness, class relations, prejudice, social identity & 26 \\
Gender and sexuality & masculinity, femininity, female-male relations, sexual violence, misogyny & 23 \\
Cultural and historical context & adaptation, cultural stereotypes, historical context, European literary tradition, colonialism & 22 \\
Setting and context & Venice, Cyprus, Ottoman Empire, Europe, England & 22 \\
\bottomrule
\end{tabular}
\end{table*}

The hits of the nine major topics amount to only 248, or 22\% of the total. Most descriptors fall into the ``long tail'' and escape the model~\cite{anderson2004}. A more serious objection concerns the descriptors themselves. Many of them would have been unfamiliar to Shakespeare's characters: otherness, ethnic identity, cultural stereotypes and colonialism belong to the vocabulary of modern criticism. The characters may well discuss these matters, which are not inventions of scholars, but they do so in other words. Querying these descriptors in the text would therefore yield little. Most descriptors reflect our critical approaches and their terminology, and they say less about the contents of the play.

Table 1 also shows how interconnected these topics are. A keyword such as ``otherness'' in Social themes overlaps with Race and with Power and manipulation. An effective account of how Shakespeare handles his topics thus requires three things. It needs a tool that registers the words the characters use to describe their situations, themselves and others. It needs semantic domains broader than single words. Finally, it needs to follow how these domains intersect as the plot unfolds (Lee et al.~\cite{lee2018} offer a different, archival route into the discourses of race around the play).

A graph is the natural tool for this task. Ours differ from the usual approach in two respects: they do not only represent character relationships through dialogue, and they are dynamic. In what follows, we use the terms graph and network interchangeably.

\subsection{Not another character network}

Graphs have become a common way to capture character relationships, through speech acts, statements or simple co-occurrence within a scene or passage. Character networks consist of nodes, which represent characters, and edges, which represent relationships. These relationships are often based on speaker-to-listener interactions within a scene or another meaningful unit of text. The underlying assumption is that mapping characters to vertices and the strength of their relationships to edges can reveal the deep structures of novels through graph-theoretic concepts. The approach has been used to classify fictional characters by their importance to the plot~\cite{seo2014}.

Character networks rest on the idea that literary works create social worlds that can be studied as social webs. Stiller et al.~\cite{stiller2003} examined the character networks of ten Shakespeare plays, measuring their size, distribution and density. Successful dramas portray fictional social networks with properties typical of human groups across ages and cultures: several nested levels, as in society, and interactions within subgroups across scenes. Similar approaches have been applied to Greek mythology~\cite{choi2004}, \emph{Les Misérables} and the novels of Stephenie Meyer, Stephen King and J. K. Rowling~\cite{bonato2016}, \emph{The Lord of the Rings}~\cite{ribeiro2016} and \emph{A Song of Ice and Fire} ~\cite{beveridge2016}. Some studies extract named entities from annotated lists of characters~\cite{elson2010,vala2015}, while others weigh relationships through lexical or sentiment analysis.

In a co-appearance graph, the nodes are characters and an edge links two characters who are on stage in the same scene, weighted by the number of such scenes. Co-appearance alone, however, may not capture relationships based on emotion or judgement. Nor does it reveal what characters talk about and how their conversations drive the dynamics of a play. Network analysis should move beyond structural description and engage with literary theory and criticism~\cite{moretti2011}.

The question touches a wider debate in the humanities: the gap between historically driven criticism, which stresses the context of literary works, and formalism, especially the kind renewed by the digital humanities. An overemphasis on context may diminish the singularity of the literary object. A rejection of context, in turn, can narrow attention to language and form, detached from the empirical details of how and why we engage with literature~\cite{felski2011}.

One way through is to take the words spoken by Shakespeare's characters and group them into semantic domains that would have made sense to Elizabethan and Jacobean speakers. Following Latour's Actor-Network Theory~\cite{latour2005}, a text such as \emph{Othello} can be treated as a nonhuman actor that modifies states of affairs, takes part in chains of events and affects actions. Recognising this agency avoids binary distinctions between subject and object, word and world, and places texts and people on the same footing~\cite{felski2011}.

Examining how the topics of \emph{Othello} are expressed and connected thus offers an alternative to character networks. It lets literary scholars assess how a text acquires resonance, the capacity to signify across time and to intersect with new semantic networks~\cite{dimock1997}. It also offers scientists a different use of networks, which captures a latent complexity distinct from that of character networks.

\subsection{Static and dynamic networks}

The second difference concerns the type of network. Most character networks are aggregate and static, while dynamic networks capture changes over time and the evolving nature of a narrative. Static networks lack temporality: it is hard to tell when edges begin or end, and they do not follow the unfolding of the story~\cite{xanthos2016}. Dynamic networks allow topological analysis over time and a better assessment of how the network evolves ~\cite{pohl2008,waumans2015}. Researchers have used them, for example, to track the progressive structuration of plays and narratives ~\cite{agarwal2013,fischer2017}.

An aggregate approach may suit some texts. A play like \emph{Othello}, however, lives on its dynamic nature: topics change, gain or lose salience, and pass from one character to another scene by scene. A dynamic network can show how a hierarchy of characters and semantic domains emerges from scene to scene. It also answers a concern of literary scholars, who note that atemporal aggregation can blur differences in characterisation, ideas and dialogue.

A character's speech habits, such as Iago's manipulative techniques, have long been scrutinised for insight into Shakespearean characterisation. Keyword analysis has served to identify distinctive styles within a play, for instance in the dialogue of \emph{Romeo and Juliet}~\cite{culpeper2009} and in five deceptive Shakespearean characters, Iago among them~\cite{archer2020}; see also Furlan and Kavalir~\cite{furlan2021}.

\section{Data and design}

\subsection{Text, semantic domains and keywords}

We use the Folger Shakespeare edition of the play~\cite{othello}, in the TEI version distributed by DraCor~\cite{fischer2019}. Stage directions are excluded. The text contains 1,182 speeches in fifteen scenes. Most analyses use the speeches of six main characters: Othello, Iago, Desdemona, Cassio, Emilia and Roderigo. They are the most central characters in the general character graph, and they hold the three top positions in every domain (Section 3.2, Table 3).

We define fourteen semantic domains, the same as in the thesis from which this study develops~\cite{magnavacchi2018}: Body, Beauty, Death, Love, Mind, Money, Nature, Pleasure, Power, Religion, See (seeing and being seen), Speak, Truth and Virtue. Each domain is represented by a list of early modern word forms, including inflections (Appendix A). The keyword lists also served a second purpose: to test whether a large language model can compile semantic fields for early modern English. Claude Opus 5.5 drafted a list of forms for each domain from its name and scope. The lists are not restricted to the vocabulary of the play: 166 of the 627 forms never occur in \emph{Othello}. The first author then reviewed and validated every form. Forms too ambiguous to assign, such as the modal ``might'' or the generic ``good'', were excluded. As an external check, we compared a sample of lemmas with the \emph{Historical Thesaurus of English} (HTE~\cite{kay2026}; \url{https://ht.ac.uk}), restricting the search to senses current in 1604. The sample comprises 21 lemmas, at least one among the most frequent of each domain. All of them have senses in the HTE categories that correspond to their domain. Some of our domains join several HTE categories. Love, for instance, gathers love, hatred and jealousy with marriage, and Truth falls within the HTE section on knowledge. About half of the lemmas also carry senses that belong to another of our domains, mostly Mind or Virtue, as \emph{jealousy} (love and suspicion) or \emph{honest} (virtue, truthfulness and chastity) show. The lists assign each form to a single domain; Section 5 discusses this limit.

We call the frequency of a domain the number of occurrences of its keywords in the text analysed up to a given point. Table 2 gives, for each domain, the number of forms in its list and its occurrences in the speeches of the six main characters and in those of all characters. The six characters utter 2,323 of the 2,692 occurrences (86\%), and the ranking of the domains by number of occurrences, from the most to the least frequent, hardly changes when all characters are counted (Spearman's $\rho = 0.97$~\cite{spearman1904}). The exception is Power, which rises from eighth to fifth place. Only 70\% of the occurrences of Power come from the six main characters: the rest belong mostly to Montano, Lodovico and Brabantio. The language of power is the one the main characters share least with the rest of the cast. It belongs largely to the officers and magistrates who frame the action, in Venice and in Cyprus. The comparison in the conclusion shows how unusual this concentration is: in none of the other seven tragedies do the six main characters utter so large a share of the keywords (86\%, against 68--76\%).

Table 2 orders the domains by their occurrences in the speeches of the six main characters. The rank of each domain in the two counts is given in brackets.

\begin{table}[htbp]
\centering
\caption{Semantic domains: number of keyword forms and number of occurrences in the speeches of the six main characters and of all characters.}\label{tab2}
\small
\begin{tabular}{lrrr}
\toprule
\textbf{Domain} & \textbf{Forms} & \textbf{Six main} & \textbf{All} \\
\midrule
Religion & 53 & 286 (1) & 329 (1) \\
Love & 39 & 260 (2) & 275 (2) \\
Mind & 55 & 220 (3) & 249 (3) \\
Virtue & 55 & 211 (4) & 245 (4) \\
Body & 62 & 185 (5) & 202 (7) \\
See & 39 & 180 (6) & 213 (6) \\
Speak & 29 & 171 (7) & 195 (8) \\
Power & 51 & 170 (8) & 242 (5) \\
Pleasure & 51 & 165 (9) & 185 (9) \\
Nature & 52 & 124 (10) & 150 (10) \\
Death & 42 & 122 (11) & 138 (12) \\
Truth & 32 & 122 (11) & 146 (11) \\
Money & 41 & 54 (13) & 62 (13) \\
Beauty & 26 & 53 (14) & 61 (14) \\
\bottomrule
\end{tabular}
\end{table}

\subsection{Cumulative rankings}

All rankings are computed cumulatively. We analyse the text up to the end of the first scene, then up to the end of the second, and so on until the whole play. The rankings at the end of each scene trace the dynamics of characters and topics. Each ranking rests on all the text that precedes it. A change of rank late in the play therefore means that the late scenes bring enough new material to outweigh everything accumulated before.

All computations were done in Python with NetworkX~\cite{hagberg2008}. Code, keyword lists and outputs are available in the replication package (Supplementary Material S1).

\section{Character networks}

The first family of graphs asks who carries each domain. A general character graph, built from all the speeches whatever their topic, selects the six main characters on which the whole study rests. Section 4 asks how the domains are linked to each other, and the two perspectives meet in the personal topic graphs of Section 4.4.

\subsection{Construction and measures}

For each domain we build a weighted undirected graph whose nodes are characters. An interaction occurs when a speech contains at least one keyword of the domain. It links the speaker to the character who spoke immediately before and to the one who speaks immediately after, within the same scene. The weight of an edge is the number of such interactions between two characters.

We also build a general character graph, which ignores the keywords. Its nodes are the characters. An edge links the speakers of every two consecutive speeches within the same scene, and its weight counts how many times the two characters speak one after the other. The general graph is thus the character graph of the play as a whole: every speech counts, whatever its topic. We rank its nodes with the same measures and the same average rank as the graphs of the domains.

On each graph we compute closeness and betweenness centrality on the unweighted graph, and eigenvector centrality, PageRank and weighted degree on the weighted graph~\cite{newman2010,bonacich2001,page1999}. Formal definitions of all measures are given in Appendix~C. We add a measure of our own, closeness$_p$: the closeness computed on the weighted graph, where the distance between two neighbouring characters is $1/p$, $p$ being the number of their interactions. Characters who interact more often are thus closer. Each measure yields a ranking. The final ranking of a character, $R_{\mathrm{average}}$, is the arithmetic mean of its positions across all measures.

\subsection{Results}

The general character graph has 28 nodes and 65 edges. Othello comes first on every measure (average rank 1.0). Desdemona follows (3.2), then Cassio and Iago (3.5 each) and Emilia (5.5). Roderigo and the Duke share the sixth place (7.5). In selecting the six main characters, we decided to keep Roderigo. His weighted degree is 119 against the Duke's 45, and the Duke speaks only in 1.3. Iago's position is remarkable. His weighted degree almost equals Othello's (537 against 544), but his betweenness is far lower than Othello's or Cassio's (0.03 against 0.34 and 0.29). Iago talks with almost everyone, yet he is rarely the only link between other characters. His exchanges are many, but they run through characters who also speak to one another. Iago works inside the network without holding it together, as befits a character who acts through others.\footnote{In the conclusion (Section 5), we compare our results on \emph{Othello} with the same analyses of seven other tragedies by Shakespeare. No character in those plays has a weighted degree close to the protagonist's and so low a betweenness: Cleopatra, Menenius and Kent stand between 0.16 and 0.18. Iago is also the only character in the eight tragedies who speaks more than the protagonist.} The six main characters also hold the three top positions in every domain (Table 3).

\begin{table}[htbp]
\centering
\caption{The three most central characters in each domain (whole play, average rank across measures; cf. $R_{\mathrm{average}}$ in Section~3.1).}\label{tab3}
\small
\begin{tabular}{llll}
\toprule
\textbf{Domain} & \textbf{First} & \textbf{Second} & \textbf{Third} \\
\midrule
Body & Othello & Iago & Desdemona \\
Beauty & Othello & Iago & Desdemona \\
Death & Othello & Iago & Emilia \\
Love & Othello & Iago & Cassio \\
Mind & Iago & Othello & Desdemona \\
Money & Othello & Iago & Desdemona \\
Nature & Othello & Iago & Cassio \\
Pleasure & Iago & Cassio & Othello \\
Power & Othello & Cassio & Iago \\
Religion & Othello & Iago & Cassio \\
See & Iago & Othello & Cassio \\
Speak & Othello & Iago & Desdemona \\
Truth & Othello & Iago & Desdemona \\
Virtue & Othello & Iago & Cassio \\
All interactions & Othello & Desdemona & Cassio / Iago \\
\bottomrule
\end{tabular}
\end{table}

Othello leads eleven domains out of fourteen. Iago leads Mind, See and Pleasure. The division of labour is suggestive: the general dominates the domains of public life and feeling, while the ensign leads those of perception, thought and appetite. Iago speaks more words than anyone (8,472 against Othello's 6,290). Othello, however, is more central. Centrality here measures how widely a character exchanges a topic; Othello is the character to whom everyone speaks. Figures 1 and 2 follow two domains in detail, Truth and Death. They are two of the domains singled out by the null model of Section~4.2.2, and in both the final scene changes the order of the characters.

\begin{figure*}[htbp]
\centering
\includegraphics[width=0.8\textwidth]{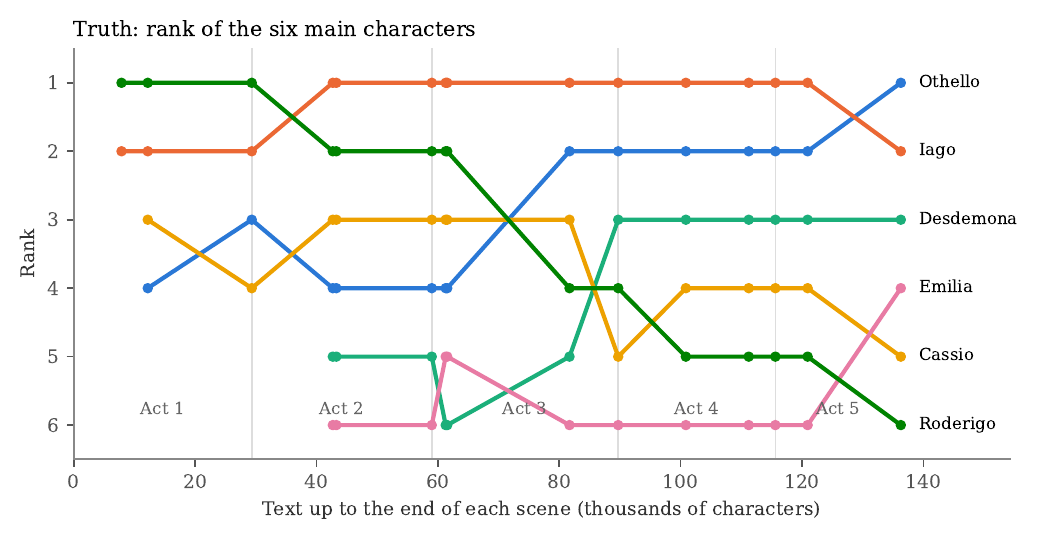}
\caption{Truth: rank of the six main characters at the end of each scene. Vertical lines mark the ends of acts.}\label{fig1}
\end{figure*}

The dynamic rankings show how these positions form. In Truth (Figure 1), Iago leads from the end of Act 1 until the last scene, when Othello overtakes him. Emilia, last for most of the play, climbs to fourth place in the final scene, where she discovers and reveals the truth. \emph{Truth, held by Iago for four acts, passes in the last scene to the character who suffers his lies and to the one who exposes them.} In Death (Figure 2), Emilia also rises late, while Othello holds the first place. These late changes are larger than they look, because the rankings are cumulative. Scene 5.2 holds 11\% of the words of the play but 20\% of the keywords of Truth. In that scene alone, Othello's weighted degree in the Truth graph rises from 88 to 121, and Emilia's from 19 to 53. The final scene thus carries enough material on truth to overturn the order built over four acts. The dynamic character rankings of Virtue, Mind, Love and Beauty are given in Appendix B (Figures B5--B8).

\begin{figure*}[htbp]
\centering
\includegraphics[width=0.8\textwidth]{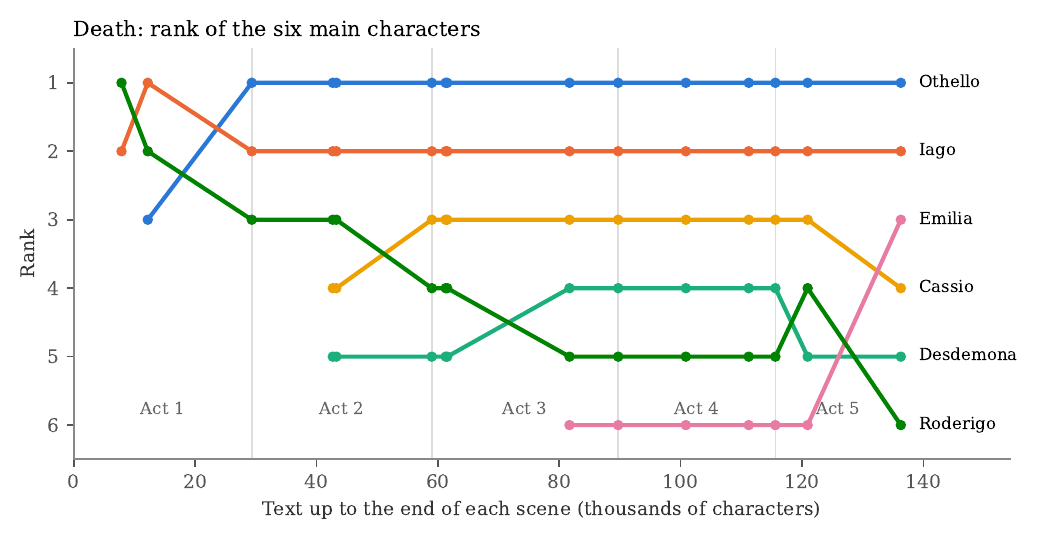}
\caption{Death: rank of the six main characters at the end of each scene.}\label{fig2}
\end{figure*}

\section{Topic networks}

The topic graphs reverse the perspective of Section 3. The domains become the nodes, and the characters return in Section 4.4, where each of them has a topic graph of his or her own.

\subsection{Construction and measures}

The second family of graphs has the domains as nodes. We consider the speeches of the six main characters, concatenated in order, and record the position of every keyword in the six main roles. A directed edge runs from domain \emph{i} to domain \emph{j} when a keyword of \emph{j} follows a keyword of \emph{i} within a window of $W$ characters ($W = 2{,}000$ in the main analysis). Closer pairs weigh more. For two keywords $p_1$ of $i$ and $p_2$ of $j$, at a distance $\mathrm{dist}(p_1,p_2)$ in characters, we set $P(p_1,p_2) = 1/\sqrt{\mathrm{dist}(p_1,p_2)}$. The weight of the edge is $\omega(i,j) = \sum_{p_1}\sum_{p_2} P(p_1,p_2)$, summed over all pairs within the window.

The slow decay of $P$ as a function of $\mathrm{dist}(p_1,p_2)$ and the wide window are intentional: together they let a keyword bind with others spoken several lines later, often by another character. The topic graph thus records exchanges across speeches, beyond the single sentence. The robustness tests with windows from 2,000 to 50 characters (Section 4.2.1) bound the effect of this choice.

On these directed graphs we compute weighted in-degree, out-degree, hub and authority scores~\cite{kleinberg1999} and PageRank, and we average the positions as before. The direction of the edges matters little: the ratio between the norms of the antisymmetric and symmetric parts of the adjacency matrix, $\|(A - A^{\mathsf{T}})/2\| \,/\, \|(A + A^{\mathsf{T}})/2\|$, is 0.05. Hubs and authorities therefore almost coincide, and so do in-degree and out-degree (Table 4). In \emph{Othello}, the domains follow one another in both directions: the symmetric graph $A + A^{\mathsf{T}}$ would give the same ranking. We keep the directed construction because the personal topic graphs, introduced momentarily, need it: there the direction separates what a character says from what he or she answers to.

For each of the six main characters we also build a personal topic graph. In it, an edge runs from \emph{i} to \emph{j} when that character utters a keyword of \emph{j} within the window after a keyword of \emph{i}, whoever uttered the latter.

For each domain $i$ we also use its total strength, $s_i = \sum_j \omega(i,j) + \sum_j \omega(j,i)$, the sum of its weighted out-degree and in-degree computed with the weights $\omega$ defined above. The total strength grows with the frequency of a domain, and it also depends on how close its keywords stand to those of the other domains.

Restricting the topic graph to the six main characters loses little. When the speeches of all other characters are added, the norm of the added matrix is 0.17 of the norm of the matrix of the six main characters.

\subsection{Topics in the whole play}

The topic graph is a complete graph from the first act: every domain is linked to every other and to itself. Measures based on shortest paths, such as betweenness, thus lose their meaning, and we rely on weighted degree, hubs, authorities and PageRank. All of them give almost the same order (Table 4). Religion, Love, Virtue and Mind form the upper tier. Body, See, Speak, Pleasure and Power form a middle tier. Truth, Death and Nature come next, and Beauty and Money sit at the bottom. The five measures agree with remarkable consistency. Pleasure and Power swap places in out-degree and hubs, and Beauty and Money in in-degree and PageRank. Religion comes first in every measure.

\begin{table}[htbp]
\centering
\caption{Centrality of the semantic domains in the whole play ($W = 2{,}000$ characters), in order of average rank.}\label{tab4}
\footnotesize\setlength{\tabcolsep}{3pt}
\begin{tabular}{lrrrrr}
\toprule
\textbf{Domain} & \textbf{In} & \textbf{Out} & \textbf{Hubs} & \textbf{Auth.} & \textbf{PR} \\
\midrule
Religion & 512.0 & 512.6 & 0.127 & 0.1261 & 0.1161 \\
Love & 455.4 & 464.2 & 0.1141 & 0.112 & 0.1046 \\
Virtue & 401.2 & 385.7 & 0.0948 & 0.0993 & 0.0933 \\
Mind & 380.7 & 371.7 & 0.0909 & 0.0929 & 0.0896 \\
Body & 324.9 & 323.5 & 0.0775 & 0.079 & 0.0777 \\
See & 314.1 & 306.9 & 0.0746 & 0.0775 & 0.0754 \\
Speak & 304.3 & 298.2 & 0.0729 & 0.0737 & 0.0734 \\
Pleasure & 282.7 & 281.0 & 0.0674 & 0.0678 & 0.0692 \\
Power & 273.0 & 282.7 & 0.0693 & 0.0663 & 0.067 \\
Truth & 238.7 & 247.7 & 0.061 & 0.0585 & 0.0598 \\
Death & 233.9 & 239.6 & 0.0566 & 0.0547 & 0.0591 \\
Nature & 215.1 & 213.8 & 0.0516 & 0.0517 & 0.0553 \\
Beauty & 88.5 & 94.0 & 0.0217 & 0.0205 & 0.0293 \\
Money & 90.5 & 93.5 & 0.0206 & 0.0201 & 0.0302 \\
\bottomrule
\end{tabular}
\end{table}

\begin{figure}[htbp]
\centering
\includegraphics[width=0.8\columnwidth]{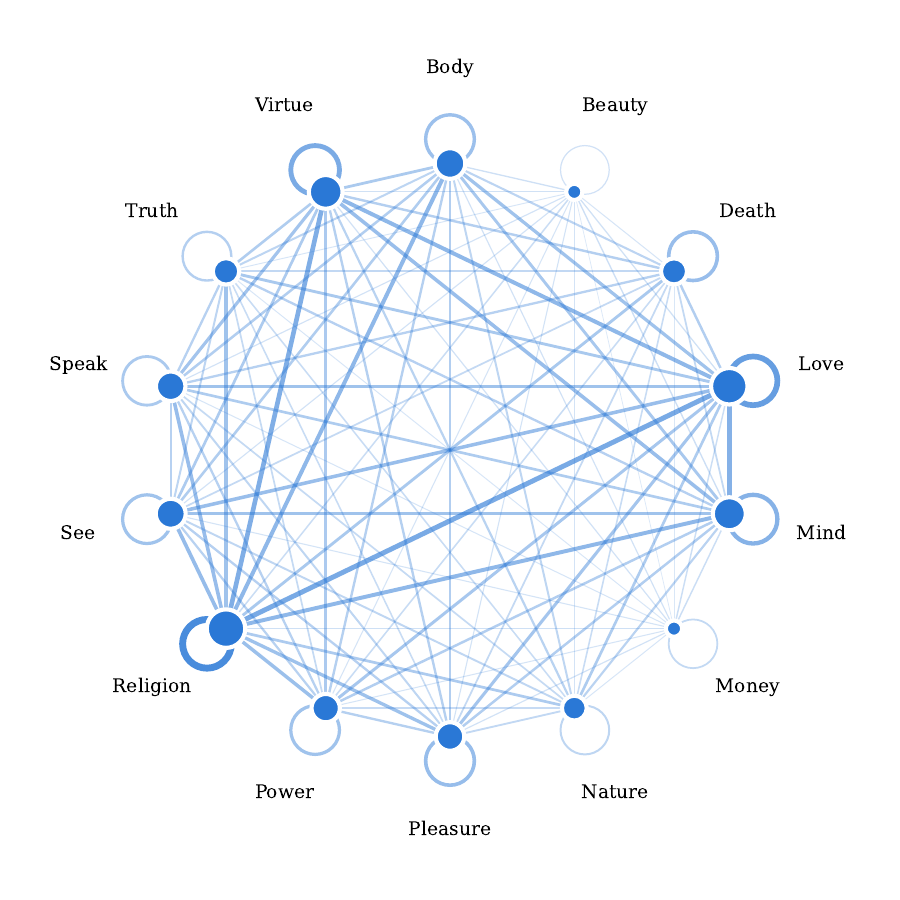}
\caption{Topic graph of the whole play. Node size is proportional to total strength (weighted in-degree plus out-degree); edge width and opacity to the weight of the link. Loops show the links of each domain with itself, on the same scale.}\label{fig3}
\end{figure}

\subsubsection{Robustness and the frequency effect}

Three tests check the stability of the results. First, we cut every keyword list to its twenty most frequent forms in the play. All domains thus have the same number of representatives. Second, we merge the domains into six macro-areas: Nature; Body-Death; Power-Money; Beauty-Pleasure-Love; Mind-Truth-See; Virtue-Religion. Speak, which fits none of them, is left out. Third, we shrink the window from 2,000 to 200, 100 and 50 characters. Agreement between rankings is measured with Kendall's $\tau$~\cite{kendall1938}.

\begin{table*}[htbp]
\centering
\caption{Final ranking of the domains under different settings, with Kendall's $\tau$ against the main ranking.}\label{tab5}
\small
\begin{tabular}{>{\raggedright\arraybackslash}p{0.18\textwidth}p{0.65\textwidth}>{\centering\arraybackslash}p{0.08\textwidth}}
\toprule
\textbf{Setting} & \textbf{Order} & \textbf{$\tau$ vs.\ main} \\
\midrule
Full lists, $W = 2{,}000$ & Religion $>$ Love $>$ Virtue $>$ Mind $>$ Body $>$ See $>$ Speak $>$ Pleasure $>$ Power $>$ Truth $>$ Death $>$ Nature $>$ Beauty $>$ Money & 1.00 \\
Full lists, $W = 200$ & Religion $>$ Love $>$ Virtue $>$ Mind $>$ Body $>$ See $>$ Speak $>$ Pleasure $>$ Power $>$ Truth $>$ Death $>$ Nature $>$ Money $>$ Beauty & 0.98 \\
Full lists, $W = 100$ & Religion $>$ Love $>$ Virtue $>$ Mind $>$ Body $>$ See $>$ Speak $>$ Truth $>$ Pleasure $>$ Power $>$ Death $>$ Nature $>$ Money $>$ Beauty & 0.93 \\
Full lists, $W = 50$ & Religion $>$ Love $>$ Virtue $>$ Mind $>$ Body $>$ Truth $>$ See $>$ Pleasure $>$ Power $>$ Speak $>$ Death $>$ Nature $>$ Beauty $>$ Money & 0.87 \\
Top 20 forms, $W = 2{,}000$ & Religion $>$ Love $>$ Virtue $>$ Mind $>$ See $>$ Speak $>$ Body $>$ Truth $>$ Power $>$ Pleasure $>$ Death $>$ Nature $>$ Money $>$ Beauty & 0.87 \\
Top 20 forms, $W = 50$ & Religion $>$ Love $>$ Virtue $>$ Mind $>$ Truth $>$ Body $>$ See $>$ Speak $>$ Power $>$ Pleasure $>$ Death $>$ Nature $>$ Money $>$ Beauty & 0.85 \\
Six macro-areas, $W = 2{,}000$ & Mind-Truth-See $>$ Virtue-Religion $>$ Beauty-Pleasure-Love $>$ Body-Death $>$ Power-Money $>$ Nature & --- \\
\bottomrule
\end{tabular}
\end{table*}

The tiers are stable (Table 5). Shrinking the window or equalising the lists moves domains within their tier but hardly across tiers, and $\tau$ never falls below 0.85. The four leading domains keep their order in every setting. The macro-areas give a slightly different picture: Mind-Truth-See comes first and Virtue-Religion second, followed by Beauty-Pleasure-Love.

The stability of the rankings, however, largely reflects the number of occurrences of each domain. The ranking of the fourteen domains reproduces the ranking by the number of their occurrences almost exactly (Spearman's $\rho = 0.98$ at $W = 2{,}000$ and 0.88 at $W = 50$). Religion has the most occurrences and ranks first; Beauty and Money have the fewest and rank last. None of the robustness tests, not even shrinking the window to $W = 50{,}$ changes the ranking given by the occurrences of the domains. Cutting the lists to twenty forms equalises their length, but the order of the domains by occurrences hardly moves ($\rho = 0.97$).

The centrality measures tell us how much the play speaks of each domain. They say little about where a domain stands among the others. In these measures, the mass of a domain counts for more than the relations among its keywords. To isolate the contribution of those relations, we ask whether the network of co-occurrences pushes a domain closer to the others, or further from them, than its mass alone would.

\subsubsection{A permutation null model}

A domain with many occurrences has many neighbours, and its centrality rises accordingly. To separate frequency from position we use a permutation null model. We keep the positions of all keyword occurrences and randomly permute the domain labels among them, 200 times. The model preserves the number of occurrences of every domain and destroys any preference of a domain for the neighbourhood of others. For each domain we compare its observed total strength $s_i$ with its mean strength across permutations, and we report the ratio and the z-score, the difference between observed and mean strength divided by the standard deviation across permutations (Appendix C). A ratio above 1 means that the domain sits closer to other domains than its frequency alone would lead one to expect. This permutation keeps the number of occurrences of each domain, but not their distribution across scenes. A domain whose words gather in scenes dense with keywords could thus appear close to the others without any particular affinity with them. We therefore run a second, stricter model, in which the labels are permuted only among the occurrences of the same scene. It preserves the number of occurrences of every domain in every scene. With 2,000 permutations the z-scores change by less than 0.5 in both models. The domains beyond $|z| = 2$ remain the same, with one exception: Pleasure in the first model ($z = -1.9$ instead of $-2.2$).

\begin{figure}[htbp]
\centering
\includegraphics[width=0.8\columnwidth]{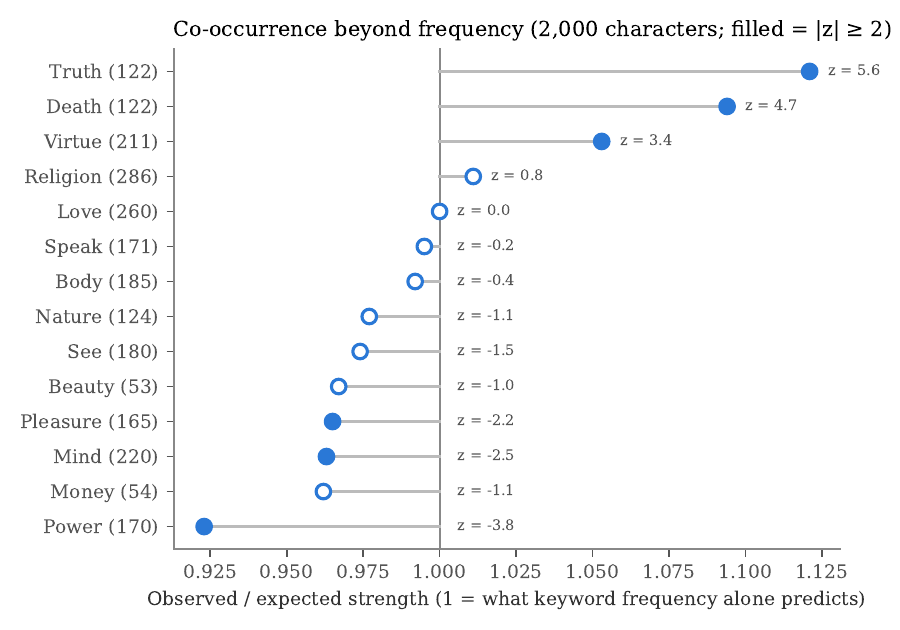}
\caption{Observed strength of each domain divided by its expected strength under 200 random permutations of the domain labels across the whole text (first null model, $W = 2{,}000$). Numbers in brackets are occurrences. Filled dots: $|z| \geq 2$.}\label{fig4}
\end{figure}

Figure 4 shows the result for the first model. \emph{Truth, Death and Virtue cluster with other domains well beyond chance} ($z = 5.6$, 4.7 and 3.4). Power does the opposite ($z = -3.8$), and so, more weakly, Mind and Pleasure. Truth keeps its excess at every window ($z = 5.9$ at $W = 50$), while Death and Virtue weaken at the narrowest one ($z = 1.7$ and 1.4). The most frequent domains, Religion and Love, behave as their frequency would lead one to expect.

The second model, which permutes the labels within each scene, changes part of this picture. Truth keeps its excess ($z = 4.9$ at $W = 2{,}000$ and 5.3 at $W = 50$), and Virtue keeps a weaker one ($z = 2.7$ and 1.2). The excess of Death vanishes ($z = -1.0$), and so does the deficit of Power ($z = -0.6$). Both depended on where their words fall in the play. Mind remains below expectation ($z = -2.2$).

The second model is the stricter test. It keeps every domain in the scenes where it actually occurs, and therefore discounts any advantage that comes from falling in dense scenes. An excess that survives it can only come from the immediate neighbourhood of the keywords. The attraction of Truth is thus a property of the language of the play, and it does not depend on where truth is spoken. Death passes the first test and fails the second. Its apparent attraction came from its position in the final act.

The two models set Death and Truth apart. That death gathers in the final act is hardly surprising in a tragedy. Act 5 holds 15\% of the text of the six main characters and 63\% of the occurrences of Death, and the final scene alone holds 46\%. That scene is also the densest in keywords (26 per thousand characters, against an average of 20). The first model measures, roughly, the weight a domain gains from where it falls, and Death gains much. The second model removes that advantage, and Death has no attraction of its own left: within a scene its words stand near the other domains no more often than chance would place them. Truth behaves in the opposite way, and its excess survives both models. What distinguishes the two domains is their capacity to bind with others. Death owes its weight to its position in the play; Truth owes it to its links with the other topics, wherever it occurs.

\subsection{Topics over time}

\begin{figure*}[htbp]
\centering
\includegraphics[width=0.8\textwidth]{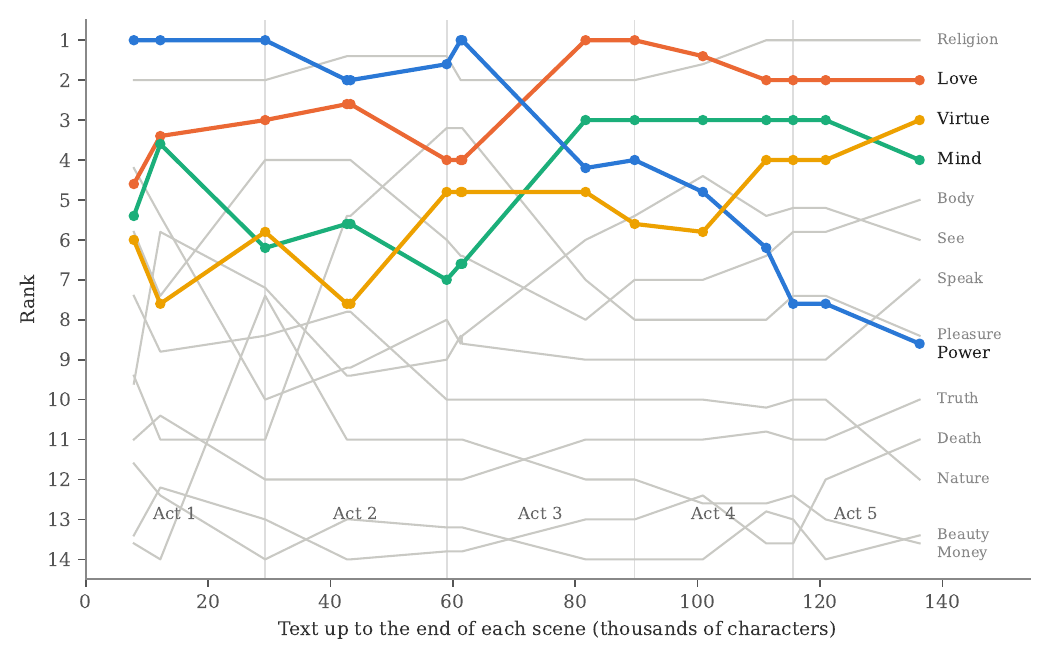}
\caption{Dynamic ranking of the fourteen domains, computed cumulatively at the end of each scene ($W = 2{,}000$). Four domains are highlighted.}\label{fig5}
\end{figure*}

Section 2.2 announced that every ranking would be computed cumulatively, scene by scene. Applied to the topic graph, this procedure makes it dynamic: recomputed at the end of each scene, the graph shows how the hierarchy of topics forms (Figure 5). Power is first or second from the opening scene to the end of 3.2. From the temptation scene (3.3) it declines without interruption and ends ninth. The decline is absolute as well as relative. Before 3.3, the longer scenes contain between 1.8 and 5.3 keywords of Power per thousand characters; from 3.3 onwards, every scene contains between 0.2 and 1.4. In the same scene Love takes the first place and Mind rises to the third, where it stays through Acts 3 and 4. Virtue climbs steadily and reaches the third place in the final scene. The rankings are cumulative. A domain that changes place in Act 3 has to outweigh the material of two full acts. The dynamic ranking thus shows a marked shift in the hierarchy of domains at the temptation scene, where the public world of command recedes and thought and desire take its place. The same shift appears with every window, with the twenty-form lists and with the macro-areas (Appendix B, Figures B1--B4; the figure for $W = 100$ is in Supplementary Material S1). We return to this shift in the conclusion, where we compare it with seven other tragedies by Shakespeare.

\subsection{Topics by character}

The topic graphs examined so far pool the speeches of the six main characters. Section 3 showed which characters carry each domain. We now reverse the question and ask how each character takes up the topics of the play.

A personal topic graph describes how one character takes up the topics of the play. It is defined as the general topic graph, with one change: a pair of keywords counts for character $X$ only when $X$ utters the second keyword. The first keyword may come from any of the six main characters, $X$ included. Technically, the weight of the edge $i \to j$ is
\begin{displaymath}
\omega_{X}(i,j) = \sum_{p_{1}}\sum_{p_{2} \| X}P(p_{1},p_{2})
\end{displaymath}
summed over all pairs within the window, where $p_2$ is uttered by the character $X$.

We rank the domains of each personal graph with the same measures and the same cumulative procedure as above. The personal topic graphs (Figure 6) show what each character turns to after any topic has been raised. Religion leads for Othello, Desdemona and Cassio. Iago ends with Love, See and Mind, and Roderigo with Mind and Virtue. Emilia's graph has the most striking movement: Virtue, near the bottom for three acts, rises in Act 4 and reaches the first place in the last scene.

\begin{figure*}[htbp]
\centering
\includegraphics[width=0.85\textwidth]{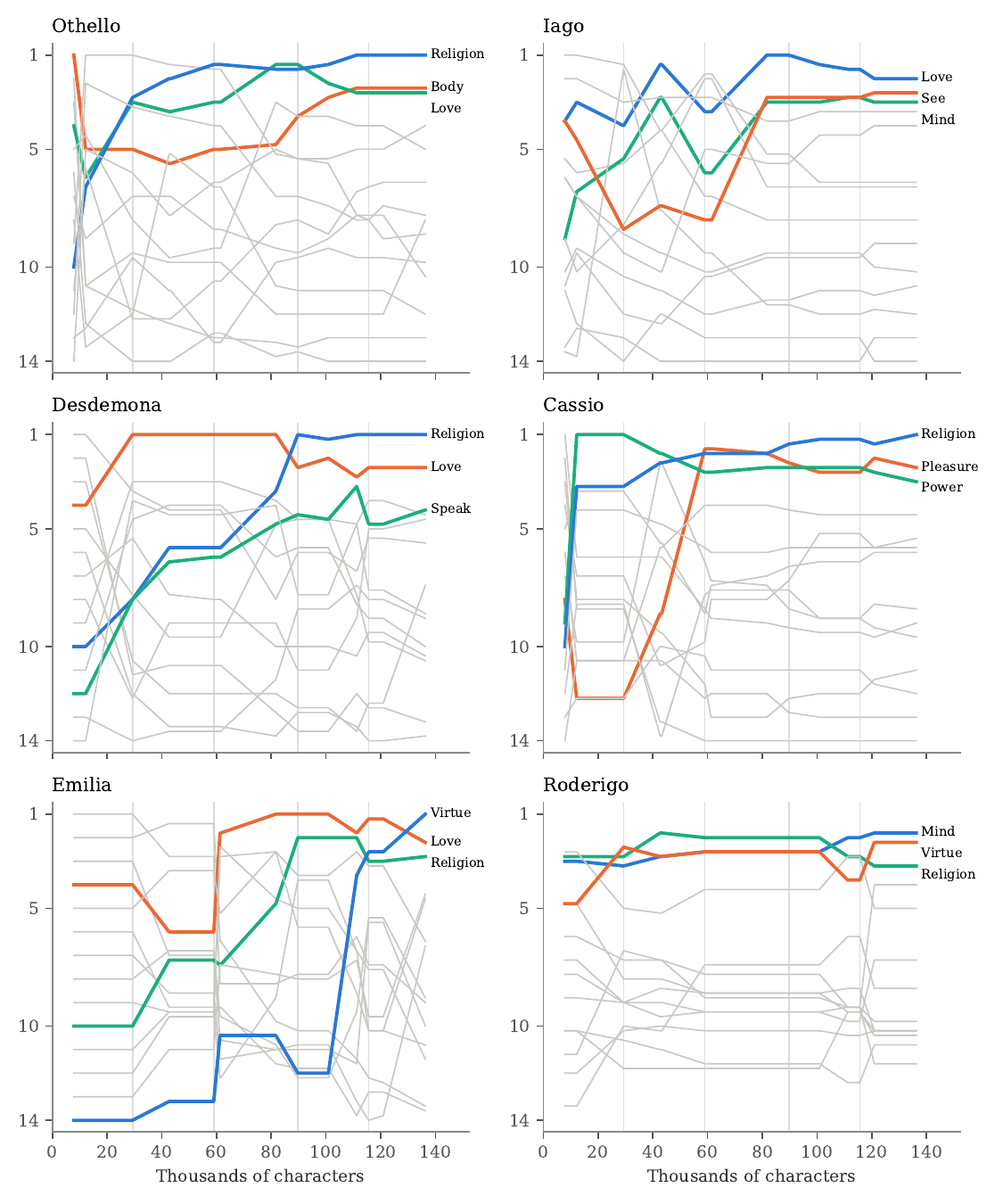}
\caption{Dynamic ranking of the domains in the speech of each main character. The three domains leading at the end of the play are highlighted.}\label{fig6}
\end{figure*}

All characters fluctuate strongly in Act 1, and the fluctuations decline afterwards. This is in large part a statistical effect: cumulative rankings rest on little text at the start and stabilise as text accumulates. Measured after Act 1, the mean change of rank between consecutive scenes peaks for Iago and Cassio in Act 2 (1.2 and 1.7 positions), for Desdemona in Acts 3--4 (0.7--0.9) and for Emilia in Acts 3--5 (1.3--1.5). Othello's topics, by contrast, are comparatively stable after Act 1 (0.3--0.7). His crisis changes what he says to others more than the order of his own topics. The characters whose topics move most in the second half are the two women. Desdemona has to answer an accusation she does not understand, and Emilia ends by exposing the plot: the events of Acts 3--5 reorganise their language. The shift of Section 4.3 shows less in the order of Othello's own concerns than in what the women, and the play as a whole, speak about.

\section{Conclusion}

Character networks tell us who matters in a play and which groups form around whom. They say little about what those characters talk about. The networks built here add that dimension. They follow fourteen semantic domains through \emph{Othello}, and they do so cumulatively, scene by scene, so that the hierarchy of topics can be watched while it forms.

The ranking of domains is stable in one sense. Its tiers survive a co-occurrence window cut from 2,000 to 50 characters and keyword lists cut to their twenty most frequent forms. Religion, Love, Virtue and Mind form the upper tier, and Beauty and Money sit at the bottom. Grouped into macro-areas, the domains fall into the order Mind-Truth-See, then Virtue-Religion. The ranking, however, reproduces that of the number of occurrences of the keywords almost exactly. Robustness tests that vary the window or the length of the lists cannot remove this effect, because they leave the order of the domains by occurrences almost unchanged. Centrality in a topic network therefore measures first of all how often a topic is named.

The permutation null models ask a different question: does a domain stand closer to the others than its frequency alone would lead one to expect? Here the answer sets two domains apart. Truth and Virtue cluster with other domains more than chance predicts, and Truth keeps its excess even when the labels are permuted only within each scene. Death clusters too in the first model, but only because its words gather in the final act, above all in its last scene, the densest of the play. Within a scene, though, they do not draw the other domains closer. The words of Truth do, wherever they occur. Death has weight in \emph{Othello}; Truth has binding power. Truth is the domain in which the play gathers its other concerns: the tragedy of a man who demands ``ocular proof'' turns on it.

The dynamic rankings sharpen the point. Power holds the first or second place until the end of 3.2. From the temptation scene onwards it declines without interruption, and its words become far less frequent, while Love takes the first place and Mind the third. The networks thus give new quantitative evidence for a marked shift in the third act. Classical and early modern dramatic theory already placed the crisis of a play at its centre. To the parts of comedy described by Donatus, Scaliger added the \emph{catastasis}, the point at which the action reaches its height~\cite{scaliger1561}.

Is this shift specific to \emph{Othello}? We repeated the analysis on seven other tragedies in the same Folger edition, taken from DraCor: \emph{Hamlet}, \emph{Macbeth}, \emph{King Lear}, \emph{Romeo and Juliet}, \emph{Julius Caesar}, \emph{Antony and Cleopatra} and \emph{Coriolanus}. The procedure is the one used for \emph{Othello}, with the same domains and keyword lists. In each play we take as main characters the six highest average ranks in the general character graph (Section 3.1). We then build the topic graph of their speeches with $W = 2{,}000$ and compute the cumulative ranking of the fourteen domains at the end of every scene (Section 4.3).

To compare the plays, we take two snapshots of each ranking, at the end of Act 2 and at the end of the play. Their agreement is measured with Kendall's $\tau$. A $\tau$ close to 1 means that the second half of the play leaves the hierarchy of the first half in place. A low $\tau$ means that the second half reorders it. We also count the domains that move by at least three places between the two snapshots. The comparison does not depend on the number of scenes, which ranges from fifteen in \emph{Othello} to forty-two in \emph{Antony and Cleopatra}. Figure 7 shows the full cumulative rankings, with the share of the text on the horizontal axis.

\emph{Othello} is the tragedy whose second half most reorders the hierarchy of its topics. Its $\tau$ is 0.56. In the other plays $\tau$ ranges from 0.71 (\emph{Antony and Cleopatra}) to 0.87 (\emph{Macbeth}). In \emph{Othello} five domains move by three places or more. In six of the other seven plays only one or two do. Elsewhere the hierarchy settles early. Power leads \emph{King Lear} from its second scene to the end, and Love leads \emph{Romeo and Juliet} almost throughout. The top three domains of \emph{Macbeth} are already in place at the end of Act 2. A single domain can travel far: Death rises from eleventh to third place in \emph{Romeo and Juliet}. The leading domain, however, stays where it is. \emph{Antony and Cleopatra} comes closest to \emph{Othello}, with five domains on the move, but its changes spread over the whole second half. Only in \emph{Othello} does the domain that stood first or second throughout the first half fall into the lower half of the ranking. In the same scene, 3.3, Love and Mind rise together.

The crisis that dramatic theory places at the centre of the play takes in \emph{Othello} a form of its own: the hierarchy of topics built in the first half is taken apart in the second. The public world of command and office recedes, and what replaces it is the private work of thought and desire. Hamlet's ``there is nothing either good or bad, but thinking makes it so'' (Folio Text, 2.2.268--70) could stand as a motto for this half of the play, and it places Shakespeare near writers touched by Pyrrhonian scepticism, Montaigne first among them.

\begin{figure*}[htbp]
\centering
\includegraphics[width=\textwidth]{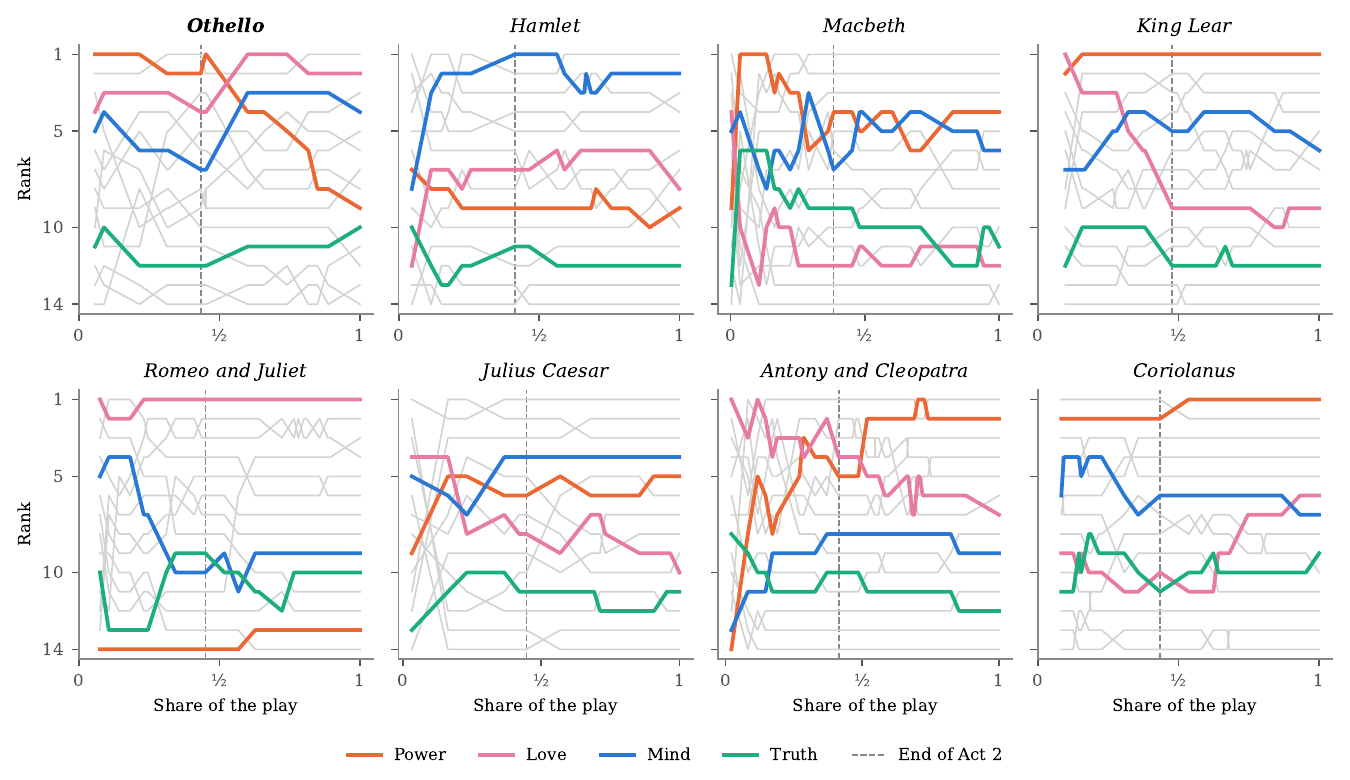}
\caption{Cumulative ranking of the fourteen domains in eight tragedies (topic graph of the six main characters, $W = 2{,}000$), plotted against the share of the text. The dashed line marks the end of Act 2. Power, Love, Mind and Truth are highlighted.}\label{fig7}
\end{figure*}

The character networks of \emph{Othello} confirm a feature familiar to qualitative criticism: six characters carry almost all the topical weight. The rankings still move in the last scenes. Othello overtakes Iago in Truth only in the final scene, and Emilia, peripheral for most of the play, climbs in the same domain at the end. Shakespeare often redistributes dramatic weight in this hidden way, and the networks make it visible.

Some limits remain. The keyword lists were compiled for this study, and a different list would move individual domains within their tier. Each form belongs to one domain only. The \emph{Historical Thesaurus of English} shows how much this simplifies: about half of the lemmas we checked carry senses in a second domain, mostly Mind or Virtue. In \emph{Othello} the cost is not neutral. \emph{Honest} joins virtue, truthfulness and chastity, and \emph{jealousy} joins love and suspicion: \emph{the words on which the plot turns are those that cross domains.} A model that lets a form belong to several domains, weighted by its senses, would measure these crossings directly. The topic graph is complete from the first act, and its shape offers no hierarchy of its own. The data do not yet tell us what Iago says about virtue in a given scene, which still requires a return to the text. The next step is to join two kinds of network, the communities of speakers and the conceptual structure of the domains. A model of that kind would come closer to the experience a human reader has of a Shakespearean play.

\section*{Use of AI Tools}
This study develops an experiment first carried out by the third author in his Master's thesis in Mathematics~\cite{magnavacchi2018}, supervised by the other two authors. The current keyword lists were drafted and all analyses were run by Claude Opus 5.5 (Anthropic), an AI model, which was also used for editing the paper. The authors checked all results and take full responsibility for the content of this article.

\section*{Data Availability Statement}
The text of \emph{Othello} and of the seven other tragedies is the Folger edition distributed by DraCor (\url{https://dracor.org/shake}). Code and outputs will be available upon request after publication of the article.

\section*{Acknowledgement}
This research is part of M.L.'s activity within the Gruppo Nazionale di Fisica Matematica, INdAM.

\bigskip\bigskip

\appendix
\section{Keyword lists}\label{appA}

\textbf{Body} (62 forms): body bodies flesh fleshly blood bloods hand hands heart hearts face faces lip lips cheek cheeks breast breasts bosom bosoms arm head heads brain brains skin limb limbs bone bones belly hair finger fingers palm foot feet knee knees neck throat forehead brow brows nose sinew sinews sweat sick sickness disease diseases health healthful physic life lives alive breath breathe womb loins.

\medskip\noindent
\textbf{Beauty} (26 forms): beauty beauties beauteous fair fairer fairest fairness lovely pretty handsome comely graceful white whiter snow alabaster rose roses complexion complexions favour favours ugly foul fouler deformed.

\medskip\noindent
\textbf{Death} (42 forms): death deaths die dies died dying dead deadly kill kills killed killing murder murders murdered murderer murderous slay slain grave graves tomb mortal mortality perish perished poison poisons poisoned strangle stab stabbed wound wounds wounded bleed bleeds bleeding bloody fatal doom corse.

\medskip\noindent
\textbf{Love} (39 forms): love loves loved loving lover lovers beloved dear dearest darling affection affections woo wooing wooed wife wives husband husbands marriage married marry wed wedded wedding kiss kisses kissed kissing embrace embraces jealous jealousy jealousies sweeting honey hate hates hated.

\medskip\noindent
\textbf{Mind} (55 forms): mind minds think thinks thought thoughts thinking imagination imagine imagined fancy fancies conceit conceits conceive wit wits wisdom wise wiser reason reasons judgment memory remember remembrance dream dreams dreamt doubt doubts doubtful suspect suspects suspicion suspicions believe believed belief opinion opinions understand understanding knowledge purpose purposes devise devised plot invention mad madness distracted perplexed perplexity.

\medskip\noindent
\textbf{Money} (41 forms): money monies purse purses gold coin ducats ducat pound pounds wealth wealthy rich riches poverty price pay paid buy bought sell sold merchant jewel jewels pearl treasure gain gains profit thrift usury debt revenue purchase bargain cost costly sum wage wages.

\medskip\noindent
\textbf{Nature} (52 forms): nature natures natural unnatural beast beasts beastly animal goat goats monkey monkeys ram ewe horse horses ass asses dog dogs toad toads wolves sea seas wind winds storm tempest tempests earth world moon sun star stars air water waters flood tree trees flower weed weeds plant field fields clime climes creature creatures.

\medskip\noindent
\textbf{Pleasure} (51 forms): pleasure pleasures pleasant delight delights delighted joy joys joyful merry mirth sport sports feast feasting wine drink drunk drunken cup cups sweet sweets sweetly appetite appetites lust lusts lusty lustful lechery lecherous desire desires desired content contentment comfort comforts happy happiness bliss revel revels dance music sing song bed beds sheets.

\medskip\noindent
\textbf{Power} (51 forms): power powers command commanded commands commander general lieutenant lieutenantry ancient duke senate senator senators state states authority office officer officers rule govern government master masters captain captains soldier soldiers war wars battle army fleet obey obedience serve served service servant servants slave slaves king kings prince noble nobly strength force forces.

\medskip\noindent
\textbf{Religion} (53 forms): heaven heavens heavenly god gods devil devils hell hellish soul souls pray prayers prayed praying grace sin sins sinful damned damn damnation christian christians christened turk turks faith angel saint saints holy sacred sacrifice vow vows swear swears swore sworn oath oaths perdition divine divinity bless blessed blessing curse cursed confess confession church.

\medskip\noindent
\textbf{See} (39 forms): see sees saw seen seeing sight sights look looks looked looking behold eye eyes view watch watched show shows showed shown seem seems seemed seeming appear appears appearance observe observed observation witness ocular glance blind visible invisible spy gaze.

\medskip\noindent
\textbf{Speak} (29 forms): speak speaks spoke spoken speaking speech word words tongue tongues talk talks talked tell tells told report reports voice cry cries whisper utter answer answers discourse prate prattle babble.

\medskip\noindent
\textbf{Truth} (32 forms): true truth truths truly untrue lie lies lying liar false falsely falsehood proof proofs prove proved certain certainty sure deceive deceived deceives deceit deception feign feigned counterfeit perjury perjured slander slanderous evidence.

\medskip\noindent
\textbf{Virtue} (55 forms): virtue virtues virtuous honest honesty honestly honour honours honourable honoured chaste chastity goodness worthy worth merit merits valiant valour modest modesty innocent innocence guiltless guilt guilty vice vices villain villains villainy villainous wicked wickedness evil shame shameful reputation credit fault faults crime crimes wrong wronged base whore strumpet bawd loyal duty dutiful trust trusty faithful.

\section{Further figures}\label{appB}
\setcounter{figure}{0}
\renewcommand{\thefigure}{B\arabic{figure}}

\begin{figure*}[htbp]
\centering
\includegraphics[width=0.73\textwidth]{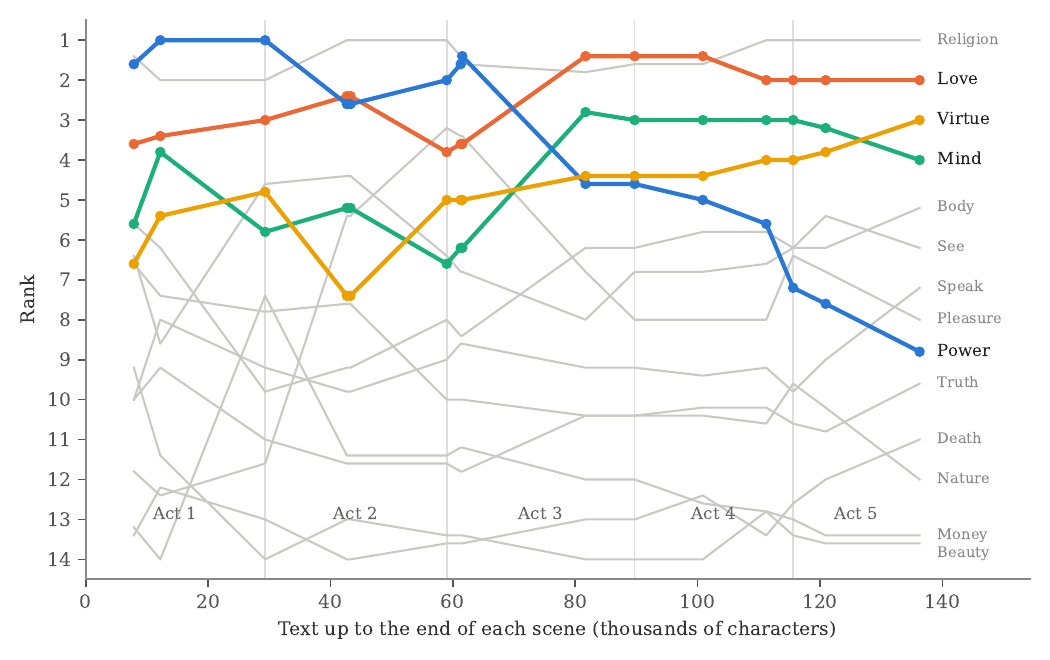}
\caption{Dynamic ranking of the domains, $W = 200$.}
\end{figure*}

\begin{figure*}[htbp]
\centering
\includegraphics[width=0.73\textwidth]{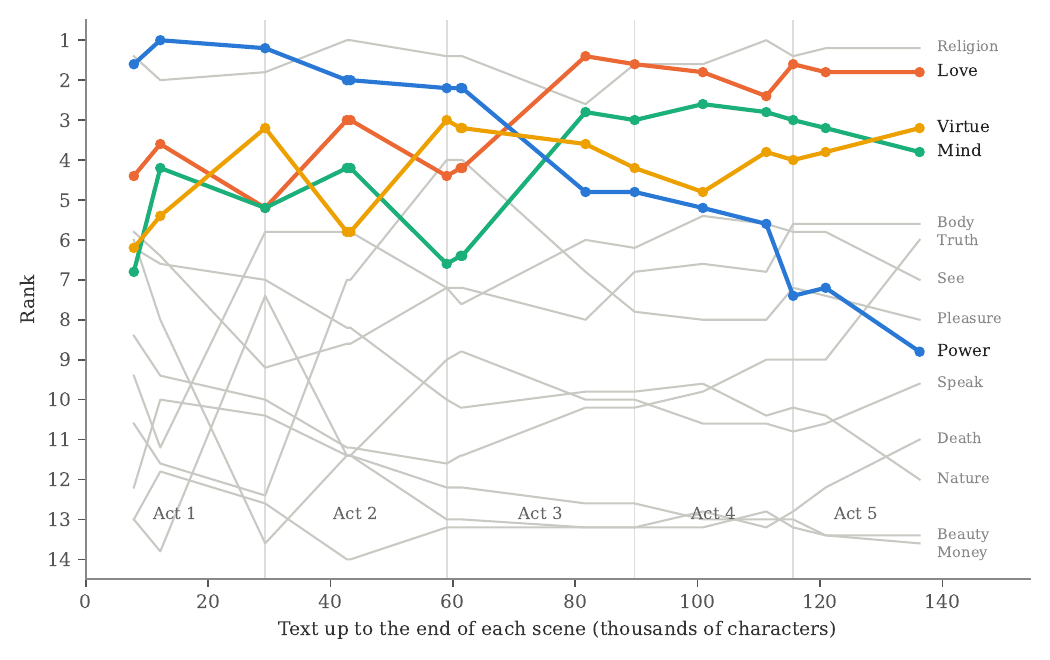}
\caption{Dynamic ranking of the domains, $W = 50$.}
\end{figure*}

\begin{figure*}[htbp]
\centering
\includegraphics[width=0.73\textwidth]{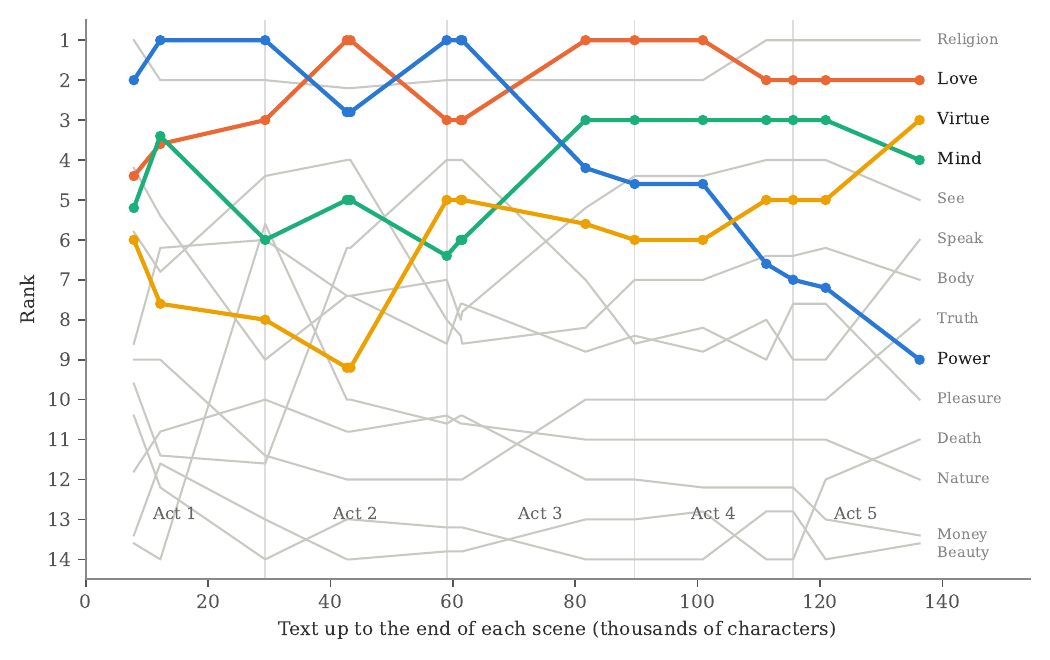}
\caption{Dynamic ranking with the twenty most frequent forms of each domain, $W = 2{,}000$.}
\end{figure*}

\begin{figure*}[htbp]
\centering
\includegraphics[width=0.73\textwidth]{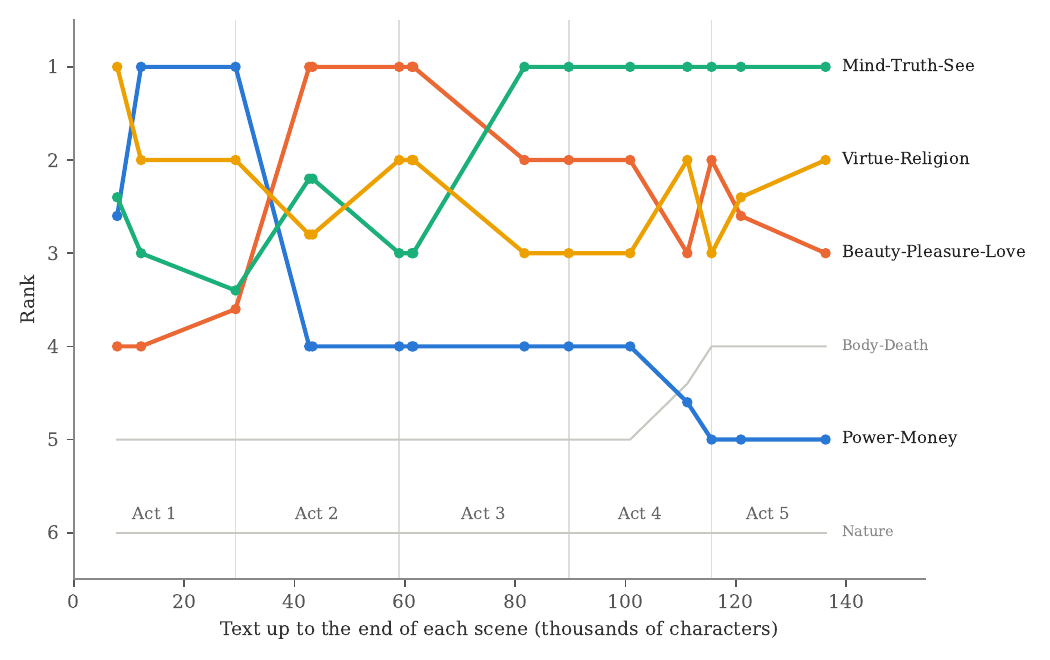}
\caption{Dynamic ranking of the six macro-areas, $W = 2{,}000$.}
\end{figure*}

\begin{figure*}[htbp]
\centering
\includegraphics[width=0.73\textwidth]{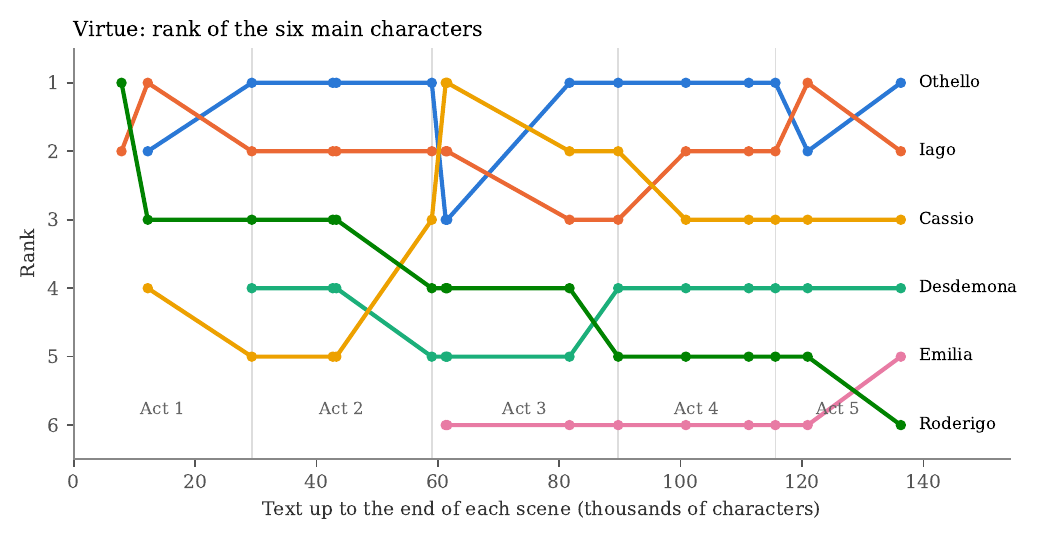}
\caption{Virtue: rank of the six main characters. Cumulative rank in the character graph of the domain (Section 3.1).}
\end{figure*}

\begin{figure*}[htbp]
\centering
\includegraphics[width=0.73\textwidth]{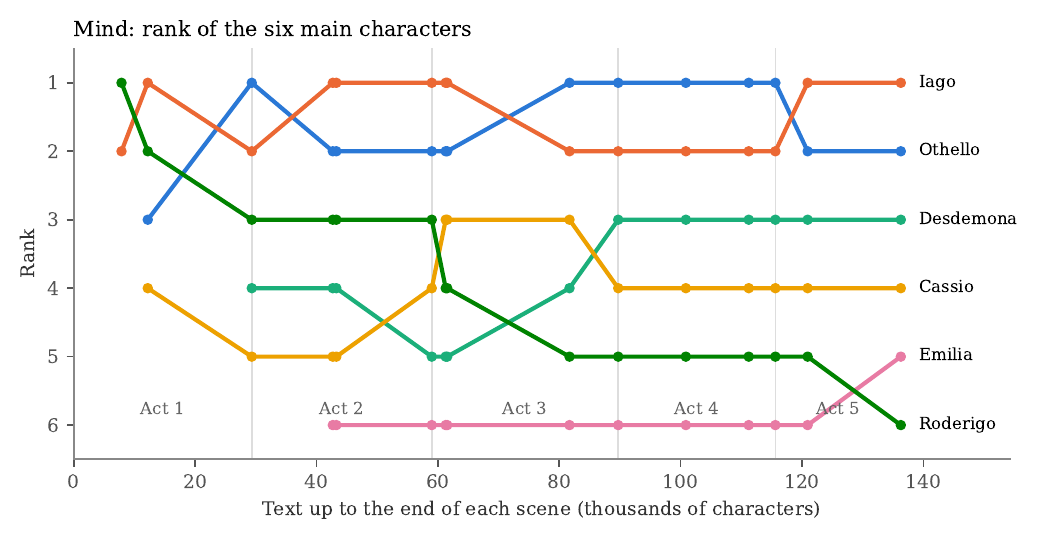}
\caption{Mind: rank of the six main characters. Cumulative rank in the character graph of the domain (Section 3.1).}
\end{figure*}

\begin{figure*}[htbp]
\centering
\includegraphics[width=0.73\textwidth]{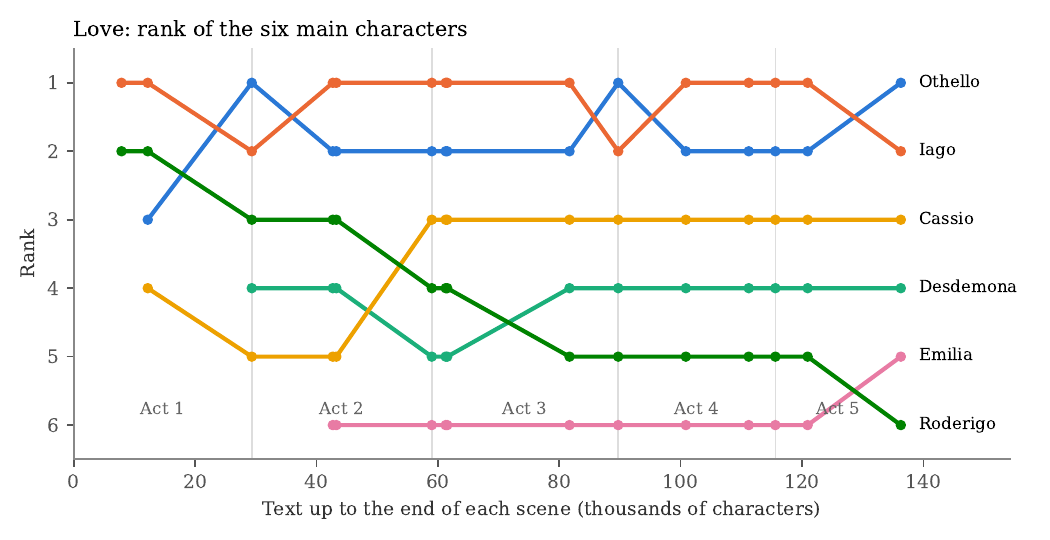}
\caption{Love: rank of the six main characters. Cumulative rank in the character graph of the domain (Section 3.1).}
\end{figure*}

\begin{figure*}[htbp]
\centering
\includegraphics[width=0.73\textwidth]{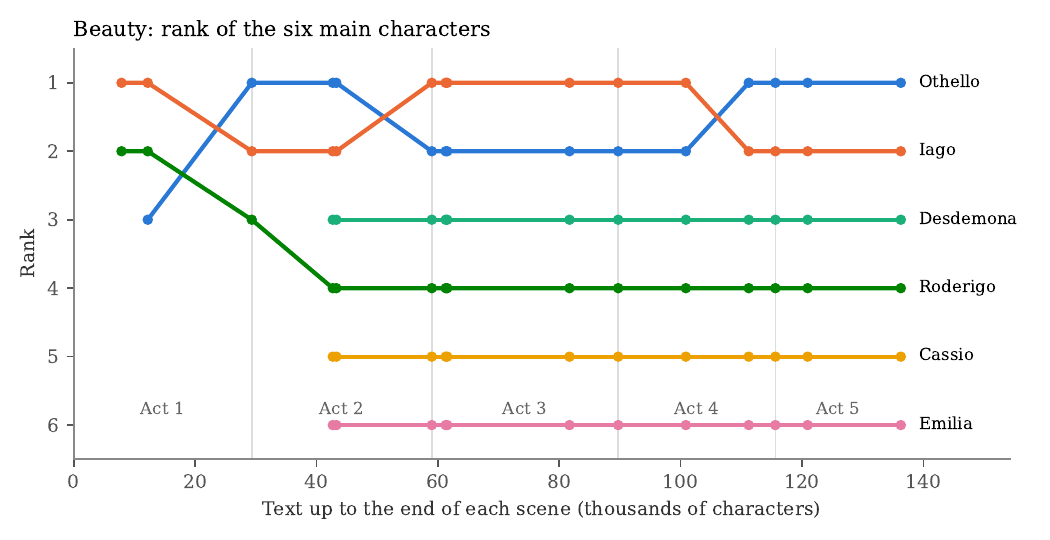}
\caption{Beauty: rank of the six main characters. Cumulative rank in the character graph of the domain (Section 3.1).}
\end{figure*}

\clearpage
\section{Definitions of the measures}\label{appC}

\subsection*{Character graphs} 
For the graph of a domain, the nodes are the characters and $n$ is their number; $w_{ab}$ is the number of interactions between characters $a$ and $b$, $d(a,b)$ the length of the shortest path between $a$ and $b$ on the unweighted graph, and $d_p(a,b)$ the length of the shortest path when every edge has length $1/w_{ab}$.

\paragraph{Weighted degree:}
\begin{displaymath}
s_{a} = \sum_{b} w_{ab}
\end{displaymath}

\paragraph{Closeness and closeness$_p$:}
\begin{displaymath}
C(a) = \frac{n - 1}{\sum_{b} d(a,b)},\qquad C_{p}(a) = \frac{n - 1}{\sum_{b} d_{p}(a,b)}
\end{displaymath}

\paragraph{Betweenness:}
\begin{displaymath}
B(a) = \frac{2}{(n - 1)(n - 2)}\sum_{s \neq a \neq t}\frac{\sigma_{st}(a)}{\sigma_{st}}
\end{displaymath}
where $\sigma_{st}$ is the number of shortest paths between $s$ and $t$, and $\sigma_{st}(a)$ the number of those that pass through $a$.

\paragraph{Eigenvector centrality:}
\begin{displaymath}
x_{a} = \frac{1}{\lambda}\sum_{b} w_{ab}\, x_{b}
\end{displaymath}
where $\lambda$ is the largest eigenvalue of the matrix $(w_{ab})$. In other words, $(x_1, x_2, \ldots, x_n)$ is the unique eigenvector of the matrix $(w_{ab})$, with positive components summing to 1, relative to the leading eigenvalue.

\paragraph{PageRank:}
\begin{displaymath}
PR(a) = \frac{1 - \alpha}{n} + \alpha\sum_{b}\frac{w_{ba}}{s_{b}}\, PR(b)
\end{displaymath}
with $\alpha = 0.85$. In other words, $(PR(1), \ldots, PR(n))$ is the unique eigenvector, with positive components summing to 1, of the matrix $\left((1 - \alpha)/n + \alpha\, w_{ba}/s_b\right)_{ab}$ relative to the eigenvalue 1.

\paragraph{Average rank:}
\begin{displaymath}
R_{\mathrm{average}}(a) = \frac{1}{m}\sum_{k} r_{k}(a)
\end{displaymath}
where $r_k(a)$ is the position of $a$ in the ranking given by measure $k$, and $m$ is the number of measures (six for character graphs, five for topic graphs).

\subsection*{Topic graphs} 

$A = (\omega(i,j))$ is the weighted adjacency matrix, with
\begin{displaymath}
\omega(i,j) = \sum_{p_{1}}\sum_{p_{2}} P(p_{1},p_{2}) = \sum_{p_{1}}\sum_{p_{2}}\frac{1}{\sqrt{\mathrm{dist}(p_{1},p_{2})}}
\end{displaymath}
summed over all pairs in which a keyword $p_1$ of $i$ is followed by a keyword $p_2$ of $j$ within $W$ characters. For the personal topic graph of character $X$, only the keywords $p_2$ uttered by $X$ are counted:
\begin{displaymath}
\omega_{X}(i,j) = \sum_{p_{1}}\sum_{p_{2} \| X}P(p_{1},p_{2})
\end{displaymath}

\paragraph{In-degree, out-degree and total strength:}
\begin{gather}
s_{\mathrm{in}}(j) = \sum_{i}\omega(i,j),\qquad s_{\mathrm{out}}(i) = \sum_{j}\omega(i,j),\\
s_{i} = s_{\mathrm{in}}(i) + s_{\mathrm{out}}(i)
\end{gather}

\paragraph{Hubs and authorities:}
\begin{displaymath}
h = A\, a,\qquad a = A^{\mathsf{T}} h
\end{displaymath}
normalised to 1 at each iteration. $h$ and $a$ are thus the leading normalised eigenvectors of $AA^{\mathsf{T}}$ and $A^{\mathsf{T}}A$.

\paragraph{PageRank:} as above, with $\omega(j,i)$ in place of $w_{ba}$ and $s_{\mathrm{out}}(j)$ in place of $s_b$.

\paragraph{Asymmetry:}
\begin{displaymath}
\frac{\left\| (A - A^{\mathsf{T}})/2 \right\|}{\left\| (A + A^{\mathsf{T}})/2 \right\|}
\end{displaymath}
where $\|\cdot\|$ is the Frobenius norm of a matrix.

\paragraph{Null model:}
\begin{displaymath}
\mathrm{ratio}_{i} = \frac{s_{i}}{\mu_{i}},\qquad z_{i} = \frac{s_{i} - \mu_{i}}{\sigma_{i}}
\end{displaymath}
where $\mu_i$ and $\sigma_i$ are the mean and standard deviation of $s_i$ over 200 random permutations of the domain labels. In the second model the labels are permuted only among the occurrences of the same scene. With 2,000 permutations the $z$-scores change by less than 0.5.

\paragraph{Agreement between rankings:}
Kendall's $\tau$ and Spearman's $\rho$, the standard rank correlation coefficients~\cite{kendall1938,spearman1904}.



\end{document}